\ifdefined\pdfoutput\pdfoutput=1\fi
\documentclass[10pt,conference]{IEEEtran}

\usepackage[T1]{fontenc}
\usepackage{mathptmx}
\usepackage{cite}
\usepackage{amsmath,amssymb}
\usepackage{url}
\usepackage{booktabs}
\usepackage{graphicx}
\usepackage{tikz}
\usetikzlibrary{positioning,arrows.meta}
\usepackage{enumitem}
\usepackage{flafter}

\begin{document}

\title{Automated Diagnosis and Repair of Failing Tests in Continuous Integration: A Production System}

\author{\IEEEauthorblockN{Moshe Atlow, Benjamin Gruenbaum, Or Itzahary, Chemi Atlow, and Assaf Natanzon}
\IEEEauthorblockA{eon.io}}

\maketitle

\begin{abstract}
Coding agents built on large language models (LLMs) propose fixes for failing tests.
Industrial reports count merged fixes.
For an intermittent test, one pass after a fix is weak evidence.
We present a system that diagnoses and repairs failing end-to-end tests in production continuous integration (CI).
An LLM agent diagnoses each failure and states its confidence.
A commercial coding agent checks each confident diagnosis and opens a pull request for review.
A statistical rule confirms a merged fix once the test passes enough later runs without its original error.
The system tried to repair 441 distinct failures, each one test failing with one error.
Engineers merged 186 of its 280 pull requests, which addressed 220 distinct failures in the monitored pipeline.
Of the merged pull requests, 76 changed product code.
The rule confirmed 154 fixes, 18 failed again, and 48 still need more runs.
For the fixes whose test ran at least 100 more times, the original error returned within these runs for 3.0\%.
The median share of runs that the test did not pass fell from 5.8\% before the merge to 1.6\% after.
Diagnosis cost 3.30 USD per run, and repair 20.96 USD per merged pull request.
\end{abstract}

\section{Introduction}
\label{sec:intro}

End-to-end tests run a deployed product against real services, so a failure can come from the product, the test, the test infrastructure, or an external service.
Eon, a company that backs up and restores data in its customers' cloud accounts, runs such tests in its continuous integration (CI) pipeline, in a test environment that is separate from the production service.
The pipeline runs about 11 times a day on the newest code, and each run executes about 860 tests, which is about 10,000 test executions a day.
Fewer than 1\% of the test executions fail.
However, a run counts as failed when any one of its tests fails, and about half of the runs failed, so engineers had failing tests to examine every day.

Coding agents built on large language models (LLMs) can now propose fixes for failing tests.
Industrial reports count the fixes that engineers merged~\cite{marginean2019sapfix,maddila2025agentic}.
At Meta, for example, engineers merged 25.5\% of the fixes that a coding agent proposed~\cite{maddila2025agentic}.
These reports do not say whether a merged fix stopped the failure.
At Microsoft, some changes that developers called fixes of flaky tests did not reduce how often the tests failed~\cite{lam2020lifecycle}.
For a test that fails in only some of its runs, one pass after the fix is weak evidence.

We present a system that repairs failing end-to-end tests automatically in Eon's production CI.
In the first stage, an LLM agent, which we call the diagnosis agent, assigns each failing test to one of six cause classes and states its confidence as a number between 0 and 1.
The classes are product regression, test bug, flaky test, data issue, infrastructure, and external service (Table~\ref{tab:classes}).
When the evidence is too weak, the agent answers unknown.
In the second stage, diagnoses with a confidence of at least 0.70 go to a commercial coding agent.
The coding agent checks the diagnosis against the code.
It then opens a pull request, that is, a proposed change to the code, or reports that no change is needed.
The change can be in the test, in the product, or in the configuration of the test infrastructure, depending on where the coding agent finds the cause.
It must not skip the test or rerun it until it passes.
Engineers review every pull request, and they can also request a fix for a diagnosis with a lower confidence.

The same cause often produces many failures.
One defect can fail several tests in the same run, and a test with an unfixed defect fails again in later runs.
The system therefore groups failures before it diagnoses or repairs them.
From each error message, it removes the details that change from run to run, such as request identifiers, timestamps, cloud resource identifiers, and numbers.
The system hashes the remaining text into a short identifier, the failure's fingerprint.
A distinct failure is one test failing with one fingerprint.

For example, a test of S3 backup writes files into a shared bucket, backs it up, restores it, and checks that every file came back.
In one run, it built its list of expected files from the whole bucket, which also held temporary files of another test, and two of these files were missing after the restore.
The diagnosis agent found that the other test's files caused the failure.
The coding agent changed the restore test to check only the files that it had written itself, and engineers merged this fix.

After a merge, the test keeps running in the CI pipeline.
We count the fix as confirmed when the test has passed enough later runs without its original error.
The number of passes is chosen so that a test still failing at its old rate would pass all of them with a probability of at most 5\%.
We estimate the old rate from the runs between the first appearance of the error and the merge.
For example, the error of the S3 test had appeared in 1 of 29 runs before the merge, so its fix needed 86 passes, and the test passed 128 runs without the error by 11 October 2026.
Until the test has passed this many runs, we say that the fix still needs more runs, and we do not count it as confirmed.

The system has been diagnosing failures in production since 20 July 2026 and repairing them since 12 August 2026.
Up to 11 October 2026, engineers merged 186 of the 280 pull requests that the system opened (66.4\%), and they added commits of their own to only 4 of the merged pull requests.
Of the merged pull requests, 76 changed the product's code.
In the pipeline that the system monitors, the merged pull requests addressed 220 distinct failures.
By 11 October 2026, the rule had confirmed 154 of the fixes, 18 had failed again, and 48 had not yet passed enough runs.
For 168 of the fixes, the test ran at least 100 times after the merge, and the original error came back within these runs for only 5 (3.0\%).
After the merge, the tests also failed less often with any error, and the median share of runs that the test did not pass fell from 5.8\% to 1.6\%.
For each of the 154 confirmed fixes, diagnosis cost an estimated 37.39 US dollars of language-model use, and repair cost 25.32 US dollars of coding-agent use.

This paper makes three contributions.
First, it describes a production system that diagnoses and repairs failing end-to-end tests and that groups repeated failures by fingerprint (Section~\ref{sec:design}).
Second, it proposes a rule that decides when the original error of a merged fix has stopped, for a test that fails only in some of its runs, based on the zero-failure success-run test of reliability engineering (Section~\ref{sec:hold}).
Third, it reports how many of the system's fixes were merged and confirmed in production and what they cost (Sections~\ref{sec:setup} and~\ref{sec:results}).

\section{Setting}
\label{sec:setting}

\subsection{Product and Tests}

Eon's service backs up and restores data in its customers' cloud accounts on Amazon Web Services (AWS), Google Cloud, and Microsoft Azure, and in hosted databases such as MongoDB Atlas.
The service runs each backup or restore job as a workflow on Temporal, a workflow engine that records every step of each workflow.
When a test fails, this record shows which step of the job failed, and the diagnosis agent reads it.
The end-to-end tests are written in TypeScript and run by the test runner that is built into Node.js.
Each test performs a real operation, such as a backup followed by a restore, against a deployed test environment and real cloud accounts.

\subsection{Release Testing}

The system diagnoses failures automatically in one pipeline, which Eon calls release testing.
Each run of release testing deploys the latest code of the main branch to a shared test environment and runs the end-to-end tests against it.
A schedule requests a run 14 times a day, and every merge to the main branch requests one as well.
GitHub Actions, which runs the pipeline, allows only one active run at a time, and in the ten days up to 11 October 2026, the median completed run took 150 minutes.
A request that arrives during an active run waits, and a newer request replaces a waiting one, so each run tests all the merges that arrived while the previous run was active.
The test environment is separate from the production service that customers use, so a failing test does not affect customers.
A release to production is a separate step, which engineers start by hand.
Between 20 July and 11 October 2026, release testing recorded test results in 943 runs, including runs that were cancelled after their tests had started.

In the 30 days up to 11 October 2026, each run executed about 860 tests, which is about 10,000 test executions a day, and fewer than 1\% of these test executions failed.
A run counts as failed when any one of its tests fails.
Of the 943 runs, 470 (49.8\%) failed, and a failed run had 12 failing tests on average, so more than 98\% of its tests passed.
Some of these failures share a single cause.
Tests are nested in groups, and when a group fails or exceeds its time limit, the test runner reports each of its unfinished tests as failed.

\subsection{Tests That Fail Only in Some Runs}

Most tests that fail in release testing fail in only a few of their runs.
In the 30 days up to 11 October 2026, release testing ran 234 times.
We counted the 1,238 tests that ran in at least 200 of these runs.
This leaves out tests that were added, removed, or renamed during the period.
Of these 1,238 tests, 494 failed at least once.
Only 7 of them failed in every run, and the other 487 failed in some runs and passed in others.
Of these 487 tests, 182 failed only once, and half failed at most twice.
Such a test passes at least 99\% of its runs, so one pass after a fix does not show that the fix worked.

\section{System Design}
\label{sec:design}

\begin{figure}[t]
\centering
\begin{tikzpicture}[
  node distance=2mm,
  box/.style={draw, rounded corners=1pt, align=left, text width=0.86\columnwidth, inner sep=3pt, font=\footnotesize},
  arr/.style={-{Stealth[length=2mm]}}]
\node[box] (cap) {\textbf{1. Capture.} A reporter sends each failing test, its run, and its error to the system at once.};
\node[box, below=of cap] (cmp) {\textbf{2. Group.} Run-specific details are removed from the error, and the rest is hashed into a fingerprint.};
\node[box, below=of cmp] (dia) {\textbf{3. Diagnose.} The diagnosis agent returns a cause class, a confidence, and its evidence.};
\node[box, below=of dia] (fix) {\textbf{4. Repair.} The coding agent checks a confident diagnosis and opens a pull request or reports that no change is needed. Engineers decide whether to merge.};
\node[box, below=of fix] (out) {\textbf{5. Check the outcome} (Section~\ref{sec:hold}). The test's runs after the merge decide whether the fix is confirmed, failed again, or still needs more runs.};
\draw[arr] (cap) -- (cmp);
\draw[arr] (cmp) -- (dia);
\draw[arr] (dia) -- (fix);
\draw[arr] (fix) -- (out);
\end{tikzpicture}
\caption{The five steps of our approach.}
\label{fig:pipeline}
\end{figure}
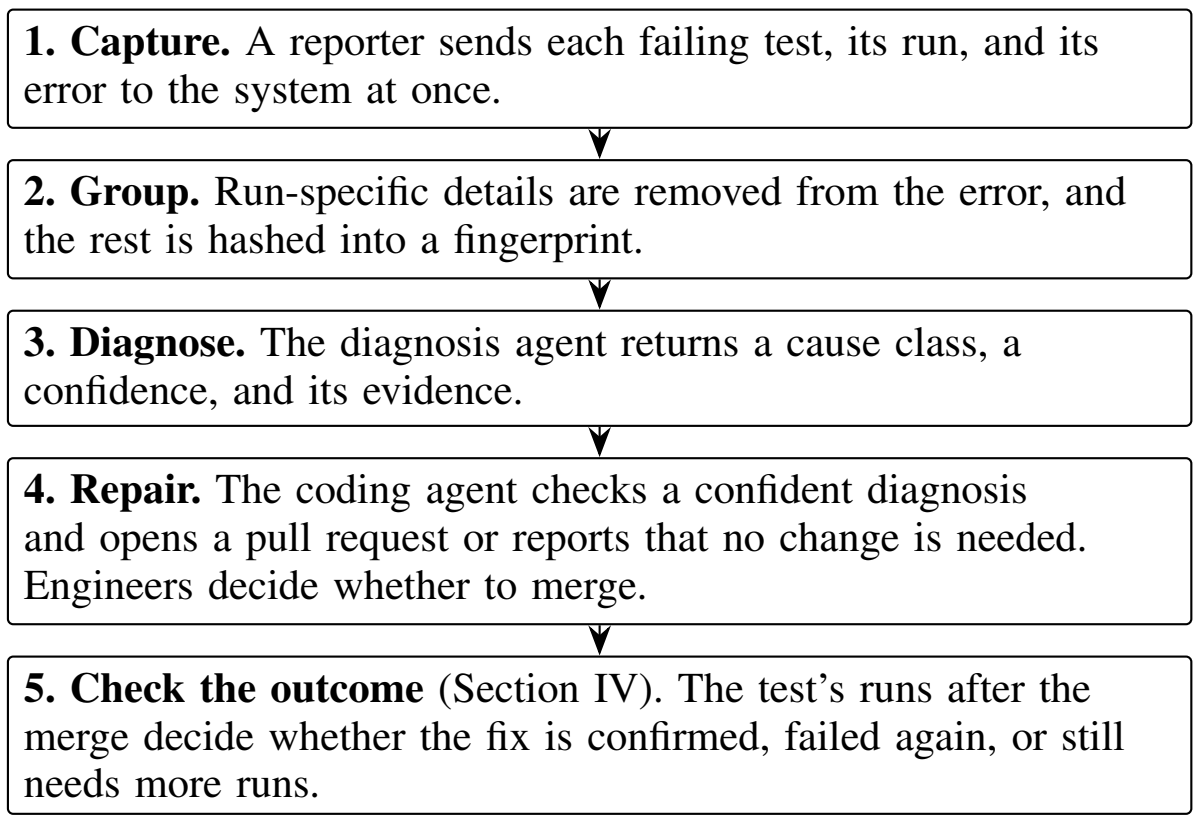

Figure~\ref{fig:pipeline} shows the five steps of the system in October 2026, and Section~\ref{sec:hold} gives the rule that we propose for Step 5.

\subsection{Step 1: Capturing Failures}
\label{sec:capture}

The first step reports failures to the system as soon as they happen.
In release testing, a small reporter module listens to the events that the Node.js test runner emits when a test finishes.
When a test fails, the reporter sends the system the test's name and file, a link to the CI run, the error message with its stack trace, and the workflow identifiers and log links that the test printed.
A diagnosis can therefore start while the other tests of the run are still running.
One error can produce many failed results.
When the setup code of a group of ten tests fails, the runner reports the group as failed with the setup error, and it reports each of the ten tests as failed without an error of its own.
The reporter sends only results that carry an error, so it sends the group's result.

\subsection{Step 2: Grouping Failures}
\label{sec:group}

The second step computes a fingerprint for each failure.
Its input is the error message and the stack trace that the reporter sent.
The system first shortens the stack trace.
It removes the frames that belong to the test runner and keeps only the first remaining frame, which names the function that raised the error, so that two tests that call the same failing helper function get the same fingerprint.

The system then replaces each value that changes from run to run with a placeholder, a step that we call masking.
These values include request identifiers, universally unique identifiers (UUIDs), timestamps, cloud resource names, IP addresses, URLs, file paths, and numbers.
For example, two throttling errors of Amazon S3 that differ only in their request identifiers both become the text ``\ldots{} StatusCode: \textless{}n\textgreater{}, RequestID: \textless{}req-id\textgreater{}, \ldots{} api error SlowDown: Please reduce your request rate.''
The fingerprint is the first 16 hexadecimal characters of the SHA-1 hash of this text, so both failures get the same fingerprint.

Masking can also put failures with different causes into one group.
Some error messages are generic and say nothing about the cause.
For example, when a test exceeds its time limit, the test runner reports only ``test timed out after \textless{}n\textgreater{}ms''.
This one text covered failures of 26 different tests, with every cause class.
The system keeps a list of such generic messages, and Step 2 does not share a diagnosis between two tests whose messages are generic.
Instead, the diagnosis agent reads the workflow history and finds the error that actually stopped the workflow, and the system computes the stored fingerprint from that error.
If the agent finds no such error, the fingerprint stays marked as generic, and the system never uses it to share a diagnosis or a fix between tests.

One execution of the diagnosis agent, which we call an agent run, takes minutes and uses millions of tokens (Section~\ref{sec:results}), so the system reuses earlier results where it can.
When two tests fail in the same run with the same fingerprint, the system runs the agent only for the first one, and the second test shares its result.
When a test fails again with the same fingerprint within 24 hours, it takes the result of its earlier failure.
Other repeats go to the diagnosis agent, which decides whether an earlier diagnosis still applies (Step 3a).

\subsection{Step 3: Diagnosing a Failure}

The third step finds the likely cause of a failure from what the reporter sent.
Its output is a diagnosis, which assigns the failure to one of the six cause classes of Table~\ref{tab:classes} or marks it as unknown, states a confidence between 0 and 1, and cites the evidence.
The diagnosis agent looks up earlier diagnoses (Step 3a), gathers evidence (3b), and chooses a cause class (3c).
It stores the diagnosis and shows it on the review page, and it never changes code.

Each class names a different party that must act on the failure.
A product regression goes to the team that owns the affected product code.
A test bug and a flaky test go to the owner of the test, and a data issue goes to the owner of the test or to the engineers who operate the test infrastructure.
An infrastructure failure also goes to these engineers.
For a failure of an external service, Eon can only wait or escalate to the provider.
Most failing tests in release testing fail in only some of their runs (Section~\ref{sec:setting}), so an intermittent failure is not automatically a flaky test.
The agent assigns the flaky test class only when it finds a pass and a fail on the same commit and can name the source of the nondeterminism.
An intermittent failure whose cause the agent locates in the product, the test code, the infrastructure, or an external service receives the class of that cause.

\textbf{Step 3a: Looking up earlier diagnoses.}
The agent reads the test's recent passes and failures, the earlier diagnoses of the same test and of other tests with the same fingerprint, and whether a fix based on each of them was merged and failed again.
Engineers read diagnoses on a review page of Eon's internal tools, where they can mark a diagnosis as wrong and enter the correct class, and the agent treats a corrected class as strong evidence.

It reuses an earlier diagnosis with the same fingerprint only if it is less than about 20 days old, no engineer has marked it as wrong, and no fix based on it has been confirmed or has failed again.
Otherwise, it builds a new diagnosis that takes the outcome of the earlier fix into account.

\textbf{Step 3b: Gathering evidence.}
The agent collects facts from the logs of the CI run, the Temporal history of the workflows that the test started, the product's logs, and the source code.
It also finds the commits and feature-flag changes since the test last passed that touched the code involved in the failure, because a flag change can alter the product's behavior without any commit.

\textbf{Step 3c: Choosing a cause class.}
The agent first writes a draft that ranks up to three cause classes.
For each class, the draft gives a confidence and the facts that support or contradict it, and each fact names its source, such as a log line, a workflow, or a commit.
A class can be the top choice only if the agent has found the evidence that Table~\ref{tab:classes} requires for it.
The agent then looks for a fact that the top class does not explain, and if it finds one, it lowers the confidence or moves another class to the top.
If the top class still has a confidence below 0.90, the agent fetches a missing fact that could change the result and repeats the draft and the check, at most twice.
If the final confidence is below 0.60, the agent marks the diagnosis as ``unknown'' and names the missing facts that would reveal the cause.
The threshold of 0.60 has applied since the first day of diagnosis and did not change during the study.
This study does not include a sensitivity analysis of the thresholds.
Section~\ref{sec:results} reports the results by confidence.
Both the agreement of graders with the diagnoses (RQ4) and the confirmation rate of the fixes (RQ1) rose with the confidence.

\begin{table}[t]
\caption{Evidence that the diagnosis agent must cite before it assigns each cause class.}
\label{tab:classes}
\footnotesize
\begin{tabular}{p{0.24\columnwidth}p{0.66\columnwidth}}
\toprule
Class & Required evidence \\
\midrule
Product regression & The failure repeats on every run and first appeared with a commit that changed the code involved, or product errors explain it and no test change could. \\
Test bug & A defect visible in the test code, such as missing cleanup, a wait too short for a healthy job, or two tests that share a resource. \\
Flaky test & A pass and a fail on the same commit, with a named source of nondeterminism. \\
Data issue & Prepared test data that is wrong for this test. \\
Infrastructure & A failure of the CI machines or the test environment, an exhausted quota, or the same error in unrelated tests. \\
External service & A third-party error, such as throttling or a server error, confirmed by logs. \\
\bottomrule
\end{tabular}
\end{table}

\subsection{Step 4: Repairing a Failure}
\label{sec:repair}

The fourth step sends a diagnosis to the coding agent, which tries to fix the failure.
Not every diagnosis is sent.
The system tracks fix attempts per distinct failure, where an attempt is one task given to the coding agent for one distinct failure.
A diagnosis is sent only if three conditions hold:
\begin{enumerate}[leftmargin=*]
\item The diagnosis has a confidence of at least 0.70.
\item No fix is already in progress for the same fingerprint. If another test's fix for this fingerprint is in progress, the new failure is attached to that fix instead of starting a second one.
\item The coding agent has not yet tried to fix this distinct failure, or its earlier attempt did not work. An attempt did not work if its pull request was closed without merging or if the test failed again with the same error after the merge.
\end{enumerate}
Because of the first condition, a diagnosis with a confidence between 0.60 and 0.70 names a class but does not lead to a fix.
The threshold of 0.70 is the only condition on the quality of a diagnosis, and a diagnosis of any cause class can lead to a fix.
It has applied since the first day of repair and did not change during the study.
An engineer can also request a fix for any diagnosis on the review page, and such a request skips the confidence condition.
The system starts at most 100 fix attempts per day and at most 10 per CI run.
These caps apply to every fix attempt, including those that engineers request.

The system gives the coding agent the full diagnosis as its task, together with written instructions.
The instructions ask the coding agent to check the diagnosis against the code and the evidence from the run before it changes anything, and to fix the cause where it lies, so that a product defect is fixed in the product and not worked around in the test.
They forbid making the test pass by hiding the failure, so the coding agent may not skip the test, mark it as unfinished, add a loop that retries until the test passes, or catch the error and ignore it.
The coding agent opens a pull request for engineers to review and never merges it.
When the system sends the same distinct failure to the coding agent a second time, the task also includes the earlier pull request and the reason that the earlier attempt did not work.

When the coding agent finishes, it sends the system a short report that states whether it agrees with the diagnosis, refines it by correcting a detail, or contradicts it by naming a different cause and class.
The report links the pull request or states that no change is needed.

\section{Deciding Whether a Fix Is Confirmed}
\label{sec:hold}

Step 5 decides whether a merged fix worked.
The system uses this decision to determine whether a failure can go to the coding agent again (Section~\ref{sec:repair}), and we use it to measure how many merged fixes worked (Section~\ref{sec:results}).
We say that a fix is confirmed when the test passed enough runs after the merge and did not fail again with its original error.
The main question is how many passes are enough.
For example, a test that failed in one of every six runs passes five runs in a row with a probability of about 40\% if the fix changed nothing, so five passes would be weak evidence.
Many tests in release testing fail less often than that.
Half of the tests that failed in only some of their runs failed at most twice in at least 200 runs (Section~\ref{sec:setting}), and a test that fails in 1 of 100 runs passes five runs in a row with a probability of 95\%.
A small fixed number of passes is therefore weak evidence for such tests, and the rule derives the required number of passes from how often the error occurred before the merge.

\subsection{The Rule}

The rule applies to each distinct failure whose fix was merged.
Its inputs are the result of the test in each run of release testing, the commit that each run deployed, the fingerprint of the diagnosis of each failure, and the time at which the fix was merged.
Sometimes engineers close the coding agent's pull request and merge a different one for the same failure, and a comment on the closed pull request names it, for example ``Superseded by \#45522''.
The rule then uses the merge of the replacement.

\textbf{Step 5a: Estimating how often the error occurs.}
Before its first appearance, the original error may not have existed, for example when a recent change introduced it.
The rule therefore estimates the failure rate from the runs between the first run in which the original error appeared and the merge.
Let $r$ be the number of these runs, including the first failing run, and let $f$ be the number of them in which the test failed with the original error.
The estimate is $p = f/r$.
For example, in the 13 runs from the first appearance of its error to the merge, one backup test failed twice with this error, so $p = 2/13$.
When the recorded runs of the test do not cover this whole period, $r$ is the number of completed runs of release testing in the period.
If the fix was merged before the test ran again, then $r = f = 1$ and $p = 1$.
A single failure can also be a rare random failure, so the rule accepts $p = 1$ only when the failure looks like a new bug.
This is the case when the test passed in its run before the failure, and the fix changed a file, or a file in the same directory, that a commit between the two runs also changed.
The commit of the passing run must be at most three days older than the commit of the failing run.
This limit excludes tests that did not run for a long time.
In one such case, 2,652 commits lay between the last pass and the failure, and a match between the fix and one of so many commits is weak evidence of a new bug.
In all other cases with $r = 1$, the rule uses the test's runs in the 90 days before the merge day.
If the test ran $r'$ times in this period and failed $f'$ times with any error, the estimate is $p = (f'+1)/(r'+2)$.
This estimate, known as Laplace's rule of succession, adds one imagined failure and one imagined pass to the counts, so that a test that never failed does not get $p = 0$.

\textbf{Step 5b: Computing the required number of passes.}
Suppose that the fix changed nothing, so the test still fails at rate $p$.
The test then passes $n$ independent runs with probability $(1-p)^n$.
The rule requires the smallest $n$ for which this probability is at most 5\%, that is, $n = \lceil \ln 0.05 / \ln(1-p) \rceil$, and at least 3 passes.
We use 5\% because it is the conventional significance level of statistical tests.
This is the zero-failure success-run test of reliability demonstration testing~\cite{oconnor2012practical}, applied with a failure rate that the rule estimates separately for each error.
For the backup test with $p = 2/13$, the fix needs 18 passes, because $(11/13)^{18}$ is about 4.9\%.
We do not cap $n$, which is 5 for $p = 0.50$, 29 for $p = 0.10$, 59 for $p = 0.05$, and 227 for $p = 1/76$.
The 5\% bound holds for an error that the fix left unchanged when runs fail independently and $p$ is the true failure rate.
Section~\ref{sec:results} checks the rule's decisions against the runs that followed them and against more cautious estimates of $p$.

\textbf{Step 5c: Examining the runs after the merge.}
After the merge, the test keeps running in release testing.
A run that was active during the merge deployed code from before the merge, although its results arrive after the merge (Section~\ref{sec:setting}).
To count only runs that contain the fix, the rule ignores all runs on the day of the merge and examines the runs of the following days, which delays a decision by at most one day.

A run counts as a pass only if the test passed in it without a retry.
Some tests run once for each cloud provider under the same name and file.
The rule treats these copies as one test, and a run counts as a pass only if all copies passed.
A failure counts against the fix only if it has the fingerprint of the original failure.
Masking replaces the file path and the line number in the kept stack frame, so a fix changes the fingerprint only if it changes the error message or renames the function that raised the error.
Step 2 computes this fingerprint from the error of every failure that the reporter sends, whether or not the failure is diagnosed.
For a generic message, the fingerprint comes from the error that the diagnosis found (Section~\ref{sec:group}).
We call such a failure a recurrence.
Any other failure does not count against the fix, and its run does not count as a pass either, because the test may have failed before it reached the fixed code.

\textbf{Step 5d: Deciding the outcome.}
The fix failed again if a recurrence occurred after the merge day.
It is confirmed if no recurrence occurred and at least $n$ runs after the merge day passed.
These passes need not be consecutive, because failures with other errors may come between them.
A fix with no recurrence and fewer than $n$ passes still needs more runs.
A recurrence also overrides an earlier confirmation.
If the original error returns after the fix was confirmed, the fix counts as failed again, and the system can send the failure to the coding agent again (Section~\ref{sec:repair}).

\section{Evaluation Setup}
\label{sec:setup}

\begin{description}[leftmargin=0pt]
\item[RQ1.] How many distinct failures did the coding agent try to fix, how many of its fixes did engineers merge, and how many merged fixes did the rule confirm?
\item[RQ2.] How often did the coding agent disagree with the diagnosis?
\item[RQ3.] What did diagnosis and repair cost for each confirmed fix, and how long did they take?
\item[RQ4.] How much diagnosis work did the system do, how did fingerprints group it, and how often did graders agree with the diagnoses?
\end{description}

\subsection{Study Period and Models}

Diagnosis started on 20 July 2026, repair started on 12 August 2026, and the study ends on 11 October 2026.
The diagnosis agent is built with the Agent Development Kit, a library from Google for building language-model agents.
Until 27 September 2026, the model was Claude Opus 4.8, served by Amazon Bedrock, the AWS service for hosted language models.
From 27 September, the model was GPT-6 Sol from OpenAI, also served by Amazon Bedrock, with Claude Sonnet 4.6 as a fallback.
The coding agent was the same commercial product for the whole study.
Because the diagnosis model changed, Section~\ref{sec:results} also reports the confirmation rate, the cost, the diagnosis time, and the agreement of graders separately for the two diagnosis models.
We assign a diagnosis to GPT-6 Sol if it was created after the change.

\subsection{Data and Units}

All production numbers come from the system's database and from the test results of release testing, which we read on 11 October 2026.
For failures of the fixed tests that have no diagnosis, we computed the fingerprint from the error text in the CI job logs, with the masking and hashing of Step 2.
Days are calendar days in Coordinated Universal Time (UTC), and each test result belongs to the day of its time stamp.
An \emph{agent run} is one execution of the diagnosis agent for one failing test in one CI run, and a \emph{diagnosis} is one result that the diagnosis agent stored.
A \emph{distinct failure} is one test failing with one fingerprint, and an \emph{attempt} is one task given to the coding agent for one distinct failure.
A \emph{pull request} is one proposed change to the code, and it can address several distinct failures.

A merged fix is \emph{confirmed} when the test has passed the number of runs that Section~\ref{sec:hold} requires and has not failed again with its original error.
For this study, we applied the rule to all runs up to 11 October 2026.
At the end of the study, each distinct failure that the coding agent attempted falls into one of four groups.
Either the fix was merged, engineers closed the pull request without merging it, the pull request is still under review, or the coding agent reported that no change was needed.
When engineers merged a replacement for the coding agent's pull request (Section~\ref{sec:hold}), we count the distinct failure as merged.
This applies to 71 of the attempted distinct failures, and the replacement can be a pull request of an engineer or another pull request of the coding agent.

If the coding agent attempted a distinct failure more than once, only the last attempt decides its group.
The groups include the attempts that engineers requested on the review page.
They exclude distinct failures that the system attached to a fix already in progress, because the coding agent did not work on them.

The outcomes that we report for the coding agent's pull requests and fixes are outcomes of the whole system.
Whether engineers merge a pull request and whether the rule confirms its fix depend on the diagnosis, on the confidence threshold, on the instructions that the system gives to the coding agent, and on the engineers who review, replace, or close the pull request.
The study does not measure the coding agent in isolation, so its numbers describe Eon's system and not the coding agent as a product.

We call a merged fix \emph{decided} when it was either confirmed or failed again.
The \emph{confirmation rate} is the percentage of decided fixes that were confirmed, so it leaves out fixes that still need more runs.
We give 95\% confidence intervals of rates as Wilson score intervals.

\subsection{Cost}

The system records the number of tokens that each agent run used and the cost of the coding agent for each attempt.
Neither cost includes the time that engineers spent reviewing diagnoses and pull requests.

We price the tokens of the diagnosis agent at the list prices of the model that produced them.
Until 27 September 2026, these are the prices of Claude Opus 4.8, which are 5, 25, and 0.50 US dollars per million input, output, and cached input tokens.
From 27 September, we use the prices of GPT-6 Sol on Amazon Bedrock, which are 2, 10, and 0.20 dollars.
The system does not record which tokens came from the fallback model or which requests exceeded 272,000 input tokens, for which GPT-6 Sol charges twice as much per input token, so this cost is a lower bound.

\section{Results}
\label{sec:results}

\subsection{RQ1: Attempts, Merges, and Confirmed Fixes}

RQ1 asks how many of the coding agent's pull requests engineers merged and how many of the resulting fixes the rule confirmed.
Engineers merged 186 of the 280 pull requests that the coding agent opened (66.4\%).
One pull request can address several distinct failures, and these merged pull requests addressed 220 distinct failures in release testing.
We call each such distinct failure, together with the merged pull request that addressed it, a fix of the coding agent.
By 11 October 2026, the rule had confirmed 154 of the 220 fixes (70.0\%), 18 had failed again (8.2\%), and 48 still needed more runs (21.8\%).
The confirmation rate is therefore 89.5\% (154 of 172 decided fixes).
This rate rests on 172 fixes, so it carries statistical uncertainty.
With 95\% confidence, the true confirmation rate of the coding agent's fixes lies between 84.1\% and 93.3\%.

\begin{table}[t]
\caption{Work of the coding agent and outcomes of the merged fixes. Diagnoses cover 20 July to 11 October 2026, and fix attempts cover 12 August to 11 October 2026. Indented rows split the row above them. The third part counts pull requests, and the second and fourth parts count distinct failures. One pull request can address several distinct failures. The 186 merged pull requests of the coding agent addressed the 220 distinct failures that the fourth part counts as its fixes.}
\label{tab:ledger}
\footnotesize
\begin{tabular}{lr}
\toprule
\multicolumn{2}{l}{\emph{Diagnoses}} \\
Diagnoses stored by the diagnosis agent & 1,772 \\
Distinct failures with a diagnosis & 1,029 \\
\midrule
\multicolumn{2}{l}{\emph{Distinct failures given to the coding agent (fix attempts)}} \\
Attempted & 441 \\
\quad Fix merged, own pull request & 197 \\
\quad Fix merged, replacement pull request & 71 \\
\quad Pull request closed without merging & 77 \\
\quad Coding agent reported no change needed & 96 \\
\midrule
\multicolumn{2}{l}{\emph{Pull requests of the coding agent (GitHub)}} \\
Opened & 280 \\
\quad Merged & 186 \\
\midrule
\multicolumn{2}{l}{\emph{Merged fixes in release testing (distinct failures)}} \\
Merged fixes & 286 \\
\quad Fixed by a pull request of the coding agent & 220 \\
\quad\quad Confirmed & 154 \\
\quad\quad Failed again & 18 \\
\quad\quad Needs more runs & 48 \\
\quad Fixed by a pull request of an engineer & 66 \\
\quad\quad Confirmed & 61 \\
\quad\quad Failed again & 0 \\
\quad\quad Needs more runs & 5 \\
\bottomrule
\end{tabular}
\end{table}

The second part of Table~\ref{tab:ledger} counts the distinct failures that the coding agent attempted.
From 12 August to 11 October 2026, it made 552 attempts on 441 distinct failures, because some distinct failures were sent to it more than once (Section~\ref{sec:repair}).
The last attempt decides the result for each distinct failure.
For 268 of them, engineers merged a pull request, either the coding agent's own (197) or a replacement (71).
For 77, engineers closed the pull request without merging it, and for 96, the coding agent reported that no change was needed.
At the end of the study, no pull request was still under review.
These 268 distinct failures and the 220 fixes above come from different records.
A replacement can come from an engineer, and the fix then counts as an engineer's fix.
A pull request of the coding agent can also address distinct failures that it never attempted, and these count among its fixes.

The last part of Table~\ref{tab:ledger} counts all fixes in release testing, including the engineers' fixes.
We took them from the stored diagnoses.
For each distinct failure, we took its latest diagnosis that names a pull request.
If that pull request or its replacement was merged, the distinct failure has a fix, and the rule judges that merge.
This gives 286 fixes.
The coding agent wrote the merged pull request for 220 of them.
For 153 of these, it had opened the pull request for the same distinct failure.
For the other 67, it had opened the pull request for another distinct failure, and that pull request also addressed them.
Engineers wrote 8 pull requests, most of them as replacements for a pull request of the coding agent, and these made the other 66 fixes.
Of the pull requests behind the 286 fixes, 31 addressed more than one distinct failure.

All 61 decided fixes of the engineers were confirmed, and 5 still needed more runs.
Together with the coding agent's 48, 53 fixes still need more runs.
These fixes addressed errors that had been rare before the merge, so the rule requires many passes for them, a median of 92.
By 11 October 2026, their tests had passed a median of 60 runs, and none of these fixes had failed again.
One pull request can make several fixes, so we also counted outcomes per pull request.
Of the coding agent's 132 merged pull requests with at least one decided fix, 116 (87.9\%) had all their decided fixes confirmed, 14 had all of them fail again, and 2 had both outcomes.
To account for fixes that share a pull request, we also computed the confidence interval of the confirmation rate by resampling whole pull requests (a bootstrap with 20,000 samples).
It is 84.2\% to 94.3\%, almost the same as the interval above.

We also split the coding agent's decided fixes by the code that they changed, by the class of the diagnosis, and by its confidence.
The confirmation rate was 93.0\% for fixes that changed only test code (93 of 100), 84.4\% for fixes that changed product code (54 of 64), and 7 of 8 for fixes to infrastructure or configuration.
By the class of the diagnosis, it was 93.1\% for test bugs (81 of 87) and 95.0\% for product regressions (19 of 20).
Infrastructure errors account for 9 of the 18 fixes that failed again, and 29 of their 38 decided fixes were confirmed.
The confirmation rate rose with the confidence of the diagnosis.
It was 84.2\% for a confidence of 0.70 to 0.79 (16 of 19), 89.1\% for 0.80 to 0.89 (123 of 138), and 9 of 9 for 0.90 and above.
The other 6 decided fixes followed a diagnosis with a confidence below 0.70, and all 6 were confirmed.

The diagnosis model changed during the study (Section~\ref{sec:setup}), so we also split the coding agent's fixes by the model that produced their diagnosis.
Of the 220 fixes, 177 followed a diagnosis by Claude Opus 4.8 and 43 a diagnosis by GPT-6 Sol.
The confirmation rate was 91.3\% for Claude Opus 4.8 (137 of 150 decided fixes) and 77.3\% for GPT-6 Sol (17 of 22).
The GPT-6 Sol period covers only the last two weeks of the study, and 21 of its 43 fixes still needed more runs.
The difference between the two rates is not significant at the 5\% level (Fisher's exact test, $p = 0.06$).

We also examined the code changes of all 186 merged pull requests of the coding agent, each of which an engineer reviewed before the merge.
Of these, 76 changed the product's code, 100 changed only end-to-end test code, and 10 changed only infrastructure or configuration files.
The coding agent wrote every commit of 182 of them, and engineers added commits to the other 4.
Engineers reverted only one of the 186.
A fix can also make a test pass by checking less or by waiting longer, so we looked for such changes.
Only one pull request added a skip, and it skips a Google Workspace check only when Google's interface cannot return a consistent read.
The pull requests added 119 lines that call assert or one of its methods, such as assert.equal, and removed 62.
Two pull requests removed more such lines than they added, and one of them deleted test cases for a capability that the product had removed.
In 17 pull requests, a changed line raises a time limit, a retry count, or a retry interval.
For example, one raises the time that a test waits for a backup job from 35 to 50 minutes.
These 17 pull requests made 18 fixes, and 11 of them were confirmed, none failed again, and 7 still need more runs.

We checked the rule's decisions against the runs that followed them.
The rule judges every fix in the same way, so this check uses all 286 fixes, of the coding agent and of the engineers.
By 11 October 2026, 224 fixes had reached their required number of passes, and the original error came back later for 9 of them (4.0\%).
Five of these 9 recurrences came on 9 October 2026, in two runs in which 165 and 66 test results failed, more than in 90\% of the runs of October.
Seven of the 9 recurrences were diagnosed, and each diagnosis named a different specific cause from the one that the fix had addressed.
The rule nevertheless counts all 9 as failed again.

The number of passes that the rule required differed widely between fixes.
For the coding agent's 154 confirmed fixes, the median was 14 passes, 51 fixes required at most 5, and 45 required 50 or more.
Only 3 passes were required for 21 of these fixes.
For 13 of them, the error had appeared once and looked like a new bug, so $p = 1$ (Step 5a).
For the other 8, the test had failed with the original error in at least two thirds of the runs since the error first appeared.
None of these 21 fixes failed again, and by 11 October 2026, their tests had passed a median of 200 runs after the merge day.
Over all 154 confirmed fixes, the tests had passed a median of 222 runs after the merge day.

The estimate of $p$ is highest, and the required number of passes lowest, when the error had appeared in only a few runs before the merge.
These fixes did not fail again more often.
Among the coding agent's 142 decided fixes whose $p$ came from the runs since the error first appeared, 2 of the 37 fixes with at most 3 such runs failed again, against 14 of the 105 fixes with more runs.
We also applied the rule with two more cautious estimates of $p$.
The first leaves out the failing run that starts the count, so that $p = f/(r+1)$.
The second treats $p$ as uncertain, gives it a beta distribution with parameters $f$ and $r-f+1$, and requires the smallest $n$ for which the predicted probability of $n$ passes is at most 5\%.
With these estimates, the confirmation rate of the coding agent's fixes was 89.4\% (152 of 170) and 87.3\% (124 of 142), against 89.5\% with the rule.
The cautious estimates left more fixes waiting for more runs, 50 and 78 instead of 48, and changed the confirmation rate by at most 2.2 points.

For the coding agent's fixes, we also used a longer follow-up that does not depend on $p$ or $n$, and therefore not on the assumptions of the rule.
For each fix whose test ran at least 100 times after the merge day, we examined the test's runs after the merge day up to the day of its 100th run.
The original error came back within these runs for 5 of 168 fixes (3.0\%).
For the 62 such fixes of the engineers, it never came back.
After the merge, the tests also passed more often.
For 183 of the coding agent's 202 fixes with runs both before and after the merge day, the share of the test's runs that were not passes was lower after the merge day than in the 90 days before it.
The median of this share fell from 5.8\% to 1.6\%.
For the engineers' fixes, it fell for 64 of 65.
This share counts every run that was not a pass, whatever the error, so it does not depend on fingerprints.

\subsection{RQ2: Disagreement of the Coding Agent}

In its reports, the coding agent contradicted the diagnosis for 41 of the 441 distinct failures that it attempted (9.3\%).
For 31 of these 41, it opened a pull request for the cause that it had found instead.

\subsection{RQ3: Cost and Time}

From 20 July to 11 October 2026, the diagnosis agent cost an estimated 5,757.30 US dollars at list prices, 5,485.55 for Claude Opus 4.8 and 271.75 for GPT-6 Sol, which is 3.30 dollars per agent run.
By model, an agent run cost 3.56 dollars with Claude Opus 4.8 (1,540 runs) and at least 1.34 dollars with GPT-6 Sol (203 runs).
The cost of repair is the cost of the coding agent, which was 3,898.80 dollars.
Over the 154 confirmed fixes of the coding agent, diagnosis cost 37.39 dollars and repair 25.32 dollars per confirmed fix, 62.70 dollars together.
The coding agent cost 7.06 dollars per attempt and 20.96 dollars per merged pull request.
The totals include every diagnosis and every attempt, including those that did not lead to a confirmed fix.

We measured the time of the diagnosis, of the engineers' review, and of the whole path from the first diagnosis to the merge.
The diagnosis agent returned a diagnosis a median of 7.4 minutes after the request over the whole study, and a median of 9.4 minutes with GPT-6 Sol.
Engineers merged the coding agent's pull requests a median of 7.5 hours after they were opened.
This time is the response time of the engineers who review the pull request, and it does not depend on the speed of the agents.
For the 273 merged fixes whose first diagnosis is recorded, the median time from the first diagnosis of the error to the merge was 19.6 hours.
Of the 186 merged pull requests of the coding agent, 157 had a single review by an engineer, engineers commented on 27, and they requested changes on 1.

\subsection{RQ4: Diagnosis Volume and Grouping}

From 20 July to 11 October 2026, the diagnosis agent ran 1,743 times, and an agent run used 2.4 million tokens on average, with 82\% of its input tokens cached.
The system stored 1,772 diagnoses, because the diagnosis agent also stores a diagnosis when an engineer asks it about a failure directly.
Infrastructure problems (37.1\%) and test bugs (32.1\%) make up more than two thirds of the diagnoses.

Fingerprints grouped the 1,772 diagnoses into 1,029 distinct failures and 537 fingerprints.
Thus 1,235 diagnoses (69.7\%) concerned a fingerprint that already had a diagnosis, and for these the diagnosis agent started from the earlier diagnoses (Step 3a).
For 45 repeats, the system reused a recent diagnosis and ran no agent at all.

Diagnoses are graded in two ways.
Engineers can grade a diagnosis on the review page, and each report of the coding agent agrees with, refines, or contradicts the diagnosis that it received.
These graders gave 849 gradings to 608 of the 1,772 diagnoses, and 720 of the gradings (84.8\%) agreed with the diagnosis.
Agreement rose with the confidence of the diagnosis: 73.0\% (103 of 141) below 0.80, 86.6\% (542 of 626) from 0.80 to 0.90, and 91.5\% (75 of 82) above 0.90.
By model, 83.7\% of the gradings agreed with the diagnoses by Claude Opus 4.8 (551 of 658), and 88.5\% agreed with those by GPT-6 Sol (169 of 191).

\section{Lessons Learned}
\label{sec:lessons}

\emph{The coding agent should verify the diagnosis before it acts on it.}
A diagnosis can describe the circumstances of a failure correctly and still place the defect in the wrong code.
Several Google Cloud restore tests used the same cloud account at the same time.
One of them failed when the product tried to save the account's connection settings and the database rejected a duplicate record.
The diagnosis agent classified the failure as a test bug with confidence 0.90, because the tests shared the account.
The coding agent agreed that the tests shared the account, but it found the cause of the error in the product.
The product replaced the account's settings by deleting the old record and inserting a new one, and it did not prevent two such replacements from running at the same time.
The coding agent added a lock in the product code and left the tests unchanged.
It also added a unit test with eight concurrent replacements, which failed with the original error before the fix and passed after it.
Engineers merged the fix, and it was confirmed.
A fix that followed only the diagnosis would have changed the tests, and the product defect would have remained.

\emph{A longer time limit needs a measured cause.}
For 9 of the coding agent's pull requests that engineers closed without a replacement, an engineer stated the reason in a comment, and 5 of these concern time limits.
In 4 of them, the coding agent raised a time limit without addressing the slow step, and in 1 it divided the same time budget differently, which hid a real failure.
One engineer wrote: ``Need to solve the long time it takes rather than bumping the timeout.''
The merged pull request that raised the wait for a backup job to 50 minutes explains in a comment how long each step of a healthy backup takes.
A coding agent should therefore change a time limit only with evidence of how long the healthy operation takes.

\emph{A test should say which step was too slow.}
When a test reports only that it timed out, any later timeout counts as a recurrence of the error that a fix addressed.
Of the 15 decided fixes with this fingerprint, 7 failed again, and without them, the coding agent's confirmation rate is 93.0\% (146 of 157).
A test that names the step that exceeded its time limit gives each slow step its own fingerprint.
\section{Threats to Validity}
\label{sec:threats}

\emph{Internal validity.}
The 5\% bound assumes independent runs and the true failure rate (Section~\ref{sec:hold}).
More cautious estimates of $p$ changed the confirmation rate by at most 2.2 points, and the 100-run follow-up does not use $p$ (RQ1).
Runs that share infrastructure can fail together.
The tests of the coding agent's confirmed fixes, however, passed a median of 222 runs after the merge day, against a median requirement of 14 passes (RQ1).
The rule follows the fingerprint of the original error, so a fix that only changed the error message would change the fingerprint.
Such a fix would not lower the share of runs that were not passes, and this share fell for 183 of the coding agent's 202 fixes with runs before and after the merge day (RQ1).
We did not run the coding agent without a diagnosis, because every attempt in production costs money and the time of a reviewing engineer.
Only distinct failures with a confident diagnosis or an engineer's request reached the coding agent, 441 of the 1,029 distinct failures with a diagnosis, and the confirmation rate rose with the confidence of the diagnosis (RQ1).
The system does not record the time that engineers spent on failing tests before or after its deployment, so the study does not measure the engineering time that it saved.
Most merged pull requests of the coding agent needed a single review by an engineer, 157 of 186 (RQ3).
The gradings of diagnoses combine engineers and the coding agent, and the system does not record their shares.
The diagnosis model changed on 27 September 2026, so the totals combine two models.
We report the confirmation rate, the cost, the diagnosis time, and the agreement of graders for each model (Section~\ref{sec:results}).
The GPT-6 Sol period covers two weeks, and its confirmation rate rests on 22 decided fixes.
The study does not include a sensitivity analysis of the confidence thresholds (Section~\ref{sec:design}).
The authors built and operate the system, and the outcomes come from production records and the rule of Section~\ref{sec:hold}, not from their judgment.
For a generic message, the fingerprint of a failure without a diagnosis cannot be computed from its text, so the rule relies on diagnoses to detect recurrences of generic errors.

\emph{External validity.}
The study covers one company and one product, with end-to-end tests written in TypeScript that run against real cloud accounts.
The confirmation rule needs only the result of each test in each run, and the grouping needs only error messages, so both can be applied to other test suites.
The rule needs frequent runs, and with about 11 recorded runs a day, it decided most fixes within days.

\section{Related Work}
\label{sec:related}

\emph{Automated program repair.}
Automated program repair generates patches that make failing tests pass.
GenProg searches for such patches with genetic programming~\cite{legoues2012genprog}, and Monperrus surveys the field~\cite{monperrus2018bibliography}.
With LLMs, ChatRepair reports the test results of each patch back to ChatGPT~\cite{xia2024chatrepair}, and RepairAgent decides on its own which repair tools to run~\cite{bouzenia2025repairagent}.
In these evaluations, each bug has a test that fails reliably before the fix, so a single passing run shows that the patch works.
In our setting, the cause is unknown and often lies outside the code under test, and many tests fail only in some runs, so we judge a fix by the test's later runs in production.

\emph{Automated repair in industry.}
SapFix repaired crashes found by automated testing in six Facebook systems~\cite{marginean2019sapfix}.
Getafix learns fix patterns from past fixes that engineers made at Facebook~\cite{bader2019getafix}.
Repairnator is a bot that monitors failing CI builds of open-source Java projects and runs repair tools on them~\cite{urli2018repairnator}.
Maddila et al.\ describe an LLM agent at Meta that fixes test failures~\cite{maddila2025agentic}.
Over three months, it proposed 1,589 changes, and engineers merged 405 of them (25.5\%).
Its task ends when the failure is resolved on the main branch, and the paper does not report whether failures returned after a merge.
Our system adds a statistical check of whether the test's later runs confirm each merged fix, and we report the cost per confirmed fix.

\emph{Diagnosis of test failures with LLMs.}
Auto-Diagnose at Google diagnoses integration test failures from their logs and posts its finding in code review~\cite{ziftci2026autodiagnose}.
Its diagnosis was correct for 90.14\% of 71 failures that the authors evaluated by hand, and it does not propose fixes.
LogSage finds the causes of failures in CI and deployment pipelines and suggests how to fix them~\cite{xu2025logsage}.
Jansson et al.\ compared single-agent and multi-agent LLM diagnosis of nightly test failures at Westermo~\cite{jansson2026westermo}.

\emph{Grouping failures.}
Drain separates the constant text of log messages from variable values~\cite{he2017drain}, and ReBucket groups crash reports by their call stacks~\cite{dang2012rebucket}.
Our fingerprint applies both ideas in a simple form to share diagnoses and fixes.

\emph{Flaky tests.}
The most common causes of flaky tests are waiting for asynchronous work, concurrency, and dependence on the order of tests~\cite{luo2014flaky,parry2022survey}.
Flakiness can be scored from how often results flip~\cite{kowalczyk2020apple}, detected from coverage~\cite{bell2018deflaker}, or separated from failures caused by bugs~\cite{lampel2021oranges}.
iFixFlakies repairs order-dependent tests~\cite{shi2019ifixflakies}, and FlakyFix guides an LLM with a predicted category of fix~\cite{fatima2024flakyfix}.
Flaky tests are usually detected by rerunning them, as in iDFlakies~\cite{lam2019idflakies}, and rare failures need many reruns.
In 24 projects, 10 reruns would have found about a quarter of the flaky tests that 10,000 reruns found~\cite{alshammari2021flakeflagger}.
These works decide whether a test is flaky.
Our rule decides whether one error of a test stopped after a fix, and it takes the number of runs from that error's own rate.

\section{Conclusion}
\label{sec:conclusion}

We presented a system that diagnoses and repairs failing end-to-end tests in Eon's release testing, and a rule that counts a merged fix as confirmed only when the test has passed enough later runs without its original error.
In two months of production use, engineers merged 186 of the 280 pull requests that the system opened, and 76 of the merged pull requests changed the product's code.
One pull request can address several distinct failures, and these pull requests addressed 220 distinct failures in release testing.
By 11 October 2026, the rule had decided 172 of these 220 fixes and confirmed 154 of them (89.5\%).
For the fixes whose test ran at least 100 more times, the original error came back within these runs for only 5 of 168 (3.0\%).
After the merge, the median share of runs that the test did not pass fell from 5.8\% to 1.6\%.
The confirmation rule applies to any test suite that records the result of each test in each run.

\section*{Data Availability}
The production data and the source code of the system are internal to Eon, and Section~\ref{sec:hold} specifies the confirmation rule completely.

\section*{Acknowledgment}
The authors wrote this paper and take full responsibility for its content.
They used Claude (Anthropic) in the Cursor editor as a writing assistant to help edit the text, and they checked every number against the data.


\end{document}